\documentclass[12pt]{article}
\usepackage[utf8]{inputenc}
\usepackage[T1]{fontenc}
\usepackage{amsmath,amssymb}
\usepackage{siunitx}
\usepackage{graphicx}
\usepackage{booktabs}
\usepackage{array}
\newif\ifreview\reviewfalse
\ifreview\usepackage[pagewise]{lineno}\fi
\usepackage[hidelinks]{hyperref}
\usepackage{cleveref}
\usepackage{geometry}
\usepackage[numbers,sort&compress]{natbib}
\usepackage[version=4]{mhchem}
\providecommand\angstrom{}
\DeclareSIUnit\angstrom{\text{\AA}}
\DeclareSIUnit\bohr{a_0}

\newcommand{\hnu}{h\nu}
\newcommand{\Eb}{E_{b}}
\newcommand{\sigpd}{\sigma_{pd}}
\newcommand{\Eim}{E_{\mathrm{im}}}
\newcommand{\zc}{z_{c}}
\newcommand{\Zeff}{Z_{\mathrm{eff}}}

\title{\bfseries Cross section and threshold law for photodetachment of
electrons from charged dielectric surfaces}

\author{
R.~E.~Montero~Franco\,$^{1,*}$,\quad D.~W.~Harberts\,$^{2}$,\quad
L.~J.~M.~Ruijs\,$^{2}$,\quad C.~Popa\,$^{2}$,\\
M.~van~de~Kerkhof\,$^{1,2}$,\quad S.~Nijdam\,$^{1}$\\[4pt]
{\small $^{1}$Department of Applied Physics, Eindhoven University of Technology,
Eindhoven, The Netherlands}\\
{\small $^{2}$ASML, Veldhoven, The Netherlands}\\
{\small $^{*}$Corresponding author: r.e.montero.franco@tue.nl}
}
\date{}

\begin{document}
\ifreview\linenumbers\fi
\maketitle

\begin{abstract}
\noindent
The charging of dielectric surfaces by plasmas influences electron emission at
plasma walls, the reliability of electrostatic chucks, and the memory effect in
dielectric-barrier discharges. Laser-stimulated photodetachment probes the
trapped charge, yet its cross section has not been derived and its threshold
behaviour at a surface is unknown. We compute the photodetachment cross section
of a surface-trapped electron with a zero-range model, whose absolute scale is set
by the measured hydrogen-anion (\ce{H^-}) peak. A hard wall suppresses the field
component parallel to the surface, and the image potential lowers the threshold
exponents, from $E^{3/2}$ to $E$ for the normal component and from $E^{5/2}$ to
$E^{2}$ for the parallel one. The cross section therefore depends on light
polarisation, by a factor of $3.5$ at an excess energy of \SI{1.2}{\electronvolt}
that grows to $34$ at \SI{0.1}{\electronvolt}. Applied to the cross sections
measured by Ussenov \textit{et al.} at normal incidence for \ce{SiO2}, \ce{Al2O3}
and $h$-BN, the model gives binding energies of
\SIrange{2.2}{2.25}{\electronvolt}, just below the \SI{532}{\nano\meter} photon
energy and above the tabulated electron affinities of \ce{SiO2} and $h$-BN. The
absolute scale agrees to within a factor of about two for a hard wall. With the
optical field at the surface included, the prediction is within a factor of $1.3$
of the measurement for \ce{SiO2} and a factor of about $4$ and $6$ below it for
the \ce{Al2O3} and $h$-BN ceramics, and it changes by about a factor of two with
the trap position. Both threshold laws and the polarisation dependence are
testable with a tunable-wavelength scan.
\end{abstract}

\section{Introduction}

The accumulation of electrons on non-conducting surfaces influences a range of
plasma--surface phenomena. It sets the secondary-electron yield and the sheath
at plasma-facing walls~\citep{Bronold2020}, the clamping force and release time
of electrostatic chucks in semiconductor lithography~\citep{Qin2007,
Kalkowski2006, vandeKerkhof2021}, and the surface memory that couples successive
discharges in dielectric-barrier devices~\citep{Tschiersch2017}. In each case the
relevant quantity is not the total charge but the energy distribution of the
trapped electrons, because the depth of a trap below the vacuum level fixes how
readily the charge is released by heat, field, or light.

Laser-stimulated photodetachment is the optical route to that distribution. A
photon of energy $\hnu$ frees a trapped electron of binding energy $\Eb$ when
$\hnu>\Eb$, and the resulting current or charge loss depends on the traps
emptied. \citet{Ussenov2024} demonstrated the method on the engineering
dielectrics \ce{SiO2}, \ce{Al2O3} and $h$-BN; for $h$-BN in particular the trap
density is what limits its use as a device insulator~\citep{Knobloch2021}. They
measured a double-exponential decay of the surface charge, reported two cross
sections per wavelength, and observed that the detachment yield does not
correlate with the tabulated electron affinity. Their measurement used two fixed
laser lines, and the cross sections were reported without an accompanying
microscopic model.

Photoemission from conductors is well understood~\citep{Kane1962, Almbladh1985},
but photodetachment from insulator surface traps is not. The image-potential
states of an electron at a dielectric wall have been
computed~\citep{Heinisch2011, Bronold2015}, and they give the binding energy, but
they do not give the photodetachment cross section or its behaviour near
threshold. The threshold behaviour matters in particular, because it determines
what a wavelength scan can resolve and whether the trapped electrons occupy
shallow image states or deep traps.

Here we derive the photodetachment cross section of a zero-range trap, in free
space and at a dielectric surface, and compare it with the measurements of
\citet{Ussenov2024}. The model leads to three results. The threshold exponents at
a surface are one half lower than in free space and depend on the polarisation
of the light. The binding energies that follow from the measured cross sections,
\SIrange{2.2}{2.25}{\electronvolt}, lie just below the \SI{532}{\nano\meter}
photon energy. At normal incidence the absolute scale agrees to within a factor of
about two for a hard wall, with the binding energy as the only fitted parameter,
and it is less well constrained once the optical field at the surface and the trap
position are included.

This paper is organised as a single line of argument.
\Cref{sec:theory} develops the theory: it first defines the quantities used
(\cref{sec:concepts}), then derives the cross section for a trap in free space
(\cref{sec:zerorange}), fixes its absolute scale (\cref{sec:scale}), and finally
adds the dielectric surface, which modifies the final state and produces two
measurable signatures (\cref{sec:halfspace}). \Cref{sec:data} applies the result
to the measurements of \citet{Ussenov2024}, with one fitted parameter per material.
\Cref{sec:discussion} discusses what the model implies for the interpretation of
the measured decay and for the design of a wavelength scan. Five appendices
carry the detail that would interrupt the argument:
\cref{app:derivation} gives the evaluation of the free-space dipole matrix
element, \cref{app:halfspace} that of the half-space matrix element,
\cref{app:step} the finite barrier and the trap position,
\cref{app:numerics} the numerical procedures behind each figure and table, and
\cref{app:manyelectron} the many-electron generalisation of \cref{eq:golden} and
the conditions under which it reduces to the one-electron form used here.

\section{Theory}
\label{sec:theory}

\subsection{Quantities and conventions}
\label{sec:concepts}

We first fix the meaning of the terms used throughout.

\paragraph{Cross section.}
The photodetachment cross section $\sigpd(\hnu)$ is the effective area a trapped
electron presents to an incident photon of energy $\hnu$. It converts a photon
flux into a detachment rate: a trap illuminated by a photon fluence $F$ (photons
per unit area) is emptied with probability $1-e^{-\sigpd F}$. It is the quantity
that turns a measured charge loss into a trap depth and a trap density, and it is
what the present work computes.

\paragraph{Trap depth.}
The binding energy $\Eb$ is an energy, not a distance: it is the separation
between the occupied trap level and the vacuum level, that is, the minimum photon
energy that frees the electron. When we call a trap deep or shallow we refer to
this energy. The distinction matters because a trapped electron may be described
in two ways. One may treat the surface charge as a reservoir that decays with one
or more time constants, in which case ``depth'' is a fitting label attached to a
decay rate. Alternatively one may treat the trap as a localised quantum state at
a definite energy below the vacuum level, in which case the depth is a spectroscopic
quantity that a photon of the right energy can address directly. We take the
second view throughout: $\Eb$ is a level, the threshold $\hnu=\Eb$ is where that
level becomes accessible, and a distribution of trap depths is a distribution of
levels rather than a set of decay constants. A surface generally carries several
such levels, from the shallow image states bound by the dielectric response of
the wall to the deep levels associated with structural defects, and the
photon energy selects among them. Which levels the measurements of
\citet{Ussenov2024} address is the question \cref{sec:data} answers.

\paragraph{Partial waves.}
A freed electron leaving the trap is described by a wavefunction that can be
decomposed into components of definite orbital angular momentum $\ell$, called
partial waves and labelled s, p, d for $\ell=0,1,2$. Near threshold the electron
is slow, and the $\ell$th partial wave grows as $k^{\ell}$ with the electron
momentum $k$, so the smallest $\ell$ that the transition allows dominates.

\paragraph{Threshold law.}
The threshold law is the functional form of $\sigpd$ just above the onset. For a
short-range binding potential and an outgoing partial wave $\ell$ it is the
Wigner law~\citep{Wigner1948, Cooper1968}
\begin{equation}
\sigpd\propto(\hnu-\Eb)^{\ell+1/2},
\label{eq:threshold}
\end{equation}
which vanishes at the onset and rises smoothly, a behaviour we call a soft onset.
\Cref{sec:halfspace} shows that the dielectric surface lowers the exponent of
\cref{eq:threshold} by one half, for energies below the image binding energy, and
that the result depends on the polarisation of the light.

\paragraph{Zero-range model.}
The zero-range model treats the binding potential as having negligible extent
compared with the size $1/\kappa$ of the bound state it supports, where
$\kappa=\sqrt{2m\Eb}/\hbar$. The bound wavefunction is then fixed entirely by
$\Eb$. It is the standard description of a weakly bound negative
ion~\citep{Ohmura1960}, and the finite extent of a real potential is recovered
through the effective range, used in \cref{sec:data}.

\subsection{Cross section for a trap in free space}
\label{sec:zerorange}

We compute $\sigpd$ in the electric-dipole approximation. It follows from Fermi's
golden rule in the length gauge~\citep[ch.~V]{Bethe1957},
\begin{equation}
\sigma(\omega)=\frac{4\pi^{2}\omega}{c}\sum_{f}
\bigl|\langle\psi_f|\,\hat{\mathbf{e}}\!\cdot\!\mathbf{r}\,|\psi_i\rangle\bigr|^{2}
\,\delta(E_f-E_i-\hbar\omega),
\label{eq:golden}
\end{equation}
where $\hnu=\hbar\omega$, $\psi_i$ is the trapped state, $\psi_f$ the final
continuum state, $\hat{\mathbf{e}}$ the photon polarisation unit vector
($|\hat{\mathbf{e}}|=1$), $\mathbf{r}$ the electron position, and $E_i$ and $E_f$
the initial and final energies. We treat one active electron: $\psi_i$ is the
state of the electron occupying the trap, $\psi_f$ its continuum state after
detachment, and the remaining electrons of the trap site are frozen and supply
the binding potential. \Cref{app:manyelectron} gives the many-electron
formulation and shows that it reduces to \cref{eq:golden} with $\psi_i$ replaced
by a Dyson orbital.

The sum runs over final states at fixed initial state. Energy conservation fixes
the magnitude of the outgoing momentum through $E_f=\hnu-\Eb$, but not its
direction, so the sum is over the continuum of emission directions at that
energy. \Cref{eq:golden} is therefore the cross section for detaching an electron
from a single trap of binding energy $\Eb$; a distribution of trap depths enters
the observed charge decay in \cref{sec:discussion}, not the single-state cross
section here.

In the zero-range model the trapped electron has the asymptotic s-wave form
$\psi_i(\mathbf{r})=\sqrt{\kappa/2\pi}\,e^{-\kappa r}/r$. The trap is localised on
the atomic scale, so its momentum-space wavefunction, the Fourier transform
$\tilde{\psi}_i(\mathbf{k})=\int e^{-i\mathbf{k}\cdot\mathbf{r}}\psi_i(\mathbf{r})\,d^{3}r
=\sqrt{8\pi\kappa}/(k^{2}+\kappa^{2})$, is well defined; the tilde denotes the
transform. Taking the final state as a plane wave
$\psi_f=e^{i\mathbf{k}\cdot\mathbf{r}}$, appropriate for a trap in free space, the
dipole matrix element $\mathbf{M}=\langle\psi_f|\mathbf{r}|\psi_i\rangle$ is a
single quantity that the momentum representation evaluates conveniently. Using
$\mathbf{r}\,e^{-i\mathbf{k}\cdot\mathbf{r}}=i\nabla_{\!\mathbf{k}}\,e^{-i\mathbf{k}\cdot\mathbf{r}}$
gives $\mathbf{M}=i\nabla_{\!\mathbf{k}}\tilde{\psi}_i(\mathbf{k})$
(\cref{app:derivation}), so
\begin{equation}
\mathbf{M}=-\,2i\sqrt{8\pi\kappa}\,\frac{\mathbf{k}}{(k^{2}+\kappa^{2})^{2}},
\qquad
|\mathbf{M}|^{2}=\frac{32\pi\kappa\,k^{2}}{(k^{2}+\kappa^{2})^{4}}.
\label{eq:matrix}
\end{equation}
Three steps then reduce \cref{eq:golden} to a closed form. First, only the matrix
element depends on the polarisation, and averaging
$|\hat{\mathbf{e}}\!\cdot\!\mathbf{M}|^{2}$ over the direction of
$\hat{\mathbf{e}}$ replaces it by $\tfrac13|\mathbf{M}|^{2}$, leaving the
prefactor $\omega$ untouched. Second, the sum over final states at fixed energy
becomes an integral over the outgoing momentum with the free-particle density of
states $\rho_{\mathrm{DOS}}(E_f)\propto k$~\citep[\S21]{Landau2013}. Third,
energy conservation fixes $k^{2}+\kappa^{2}=2m\hbar\omega/\hbar^{2}$. The factor
$(\hnu)^{-3}$ follows from $(k^{2}+\kappa^{2})^{-4}$ with the explicit $\omega$,
and the power $3/2$ from
$k^{2}\rho_{\mathrm{DOS}}\propto k^{3}\propto(\hnu-\Eb)^{3/2}$, giving
\begin{equation}
\sigpd(\hnu)=A\,\sqrt{\Eb}\,\frac{(\hnu-\Eb)^{3/2}}{(\hnu)^{3}},
\qquad \hnu>\Eb.
\label{eq:sigma}
\end{equation}
The full evaluation is given in \cref{app:derivation}.

The exponent $3/2$ follows from \cref{eq:threshold} with $\ell=1$. The trap state
is s-like ($\ell=0$) and the dipole rule requires $\Delta\ell=\pm1$, so the
electron leaves in a p wave. An outgoing s wave is forbidden by the selection
rule, and $\ell=2$ is not reachable from an s state in one dipole step, so
$\ell=1$ is the only open channel. The cross section vanishes at $\hnu=\Eb$,
peaks at $\hnu=2\Eb$ where $\sigpd=A/(8\Eb)$, and falls as $(\hnu)^{-3/2}$ far
above threshold, because the numerator contributes $(\hnu)^{3/2}$ and the
denominator $(\hnu)^{3}$.

\subsection{Absolute scale}
\label{sec:scale}

In the zero-range model the prefactor $A$ depends only on fundamental constants
and \cref{eq:sigma} depends on the binding potential only through $\Eb$, so any
short-range trap with the same $\Eb$ shares the same asymptotic wavefunction
and the same $A$. We fix $A$ from \ce{H^-}, a system to which the zero-range
model with an effective-range correction has been
applied~\citep{Ohmura1960} and for which the cross section is well established
by close-coupling calculation~\citep{Wishart1979}. Its accepted peak,
$\sigma_{\max}\approx\SI{4.0e-17}{\square\centi\meter}$ near the zero-range
model's own peak $\hnu=2\Eb^{\mathrm{H^-}}=\SI{1.51}{\electronvolt}$, gives
$A=8\Eb^{\mathrm{H^-}}\sigma_{\max}=2.41\times10^{-20}\,\mathrm{m^{2}\,eV}$.

This calibration is not free of an assumption about short-range structure.
Evaluated from fundamental constants alone, with no effective-range
correction, \cref{eq:sigma} gives
$\sigma_{\max}^{\mathrm{bare}}=4\pi/(3c\kappa^{2})\approx\SI{1.5e-17}{\square\centi\meter}$
for \ce{H^-}, a factor of \num{2.6} below the accepted peak. \ce{H^-}'s own
peak is therefore already enhanced by its effective range,
$\kappa\rho\approx0.6$~\citep{Ohmura1960}, and fixing $A$ from the measured
peak carries that enhancement into the prefactor used for every other
material. Applying the same $A$ to a dielectric trap therefore assumes a
comparable short-range normalisation, in addition to the same $\Eb$;
\cref{sec:data} returns to how well that assumption holds. The calibration itself
is accurate to about \SI{3}{\percent}. \citet{Wishart1979} reports a cross section
converged to better than \SI{1}{\percent}. With $A$ fixed at the peak, the
zero-range law reproduces his table to within \SI{4}{\percent} over
$E/\Eb=\numrange{0.2}{1.8}$, and the value of $A$ that fits the table over
$E/\Eb=\numrange{0.03}{1.6}$ varies by \SI{2.5}{\percent}. His value at
\SI{528}{\nano\meter} lies \SI{6}{\percent} below the measurement quoted there,
which carries \SI{10}{\percent} uncertainty. We use \SI{2.7}{\percent}, the
quadrature sum of the first two terms.

\subsection{The dielectric surface}
\label{sec:halfspace}

\Cref{sec:zerorange} takes the final state as a plane wave, which describes a
trap in free space. At a surface this is not correct, and the correction is the
part of the problem specific to a dielectric.

A detached electron in the vacuum half-space $z>0$ is attracted by its dielectric
image. An electron at height $z$ induces an image charge $-\beta e$ at depth $z$,
with $\beta=(\varepsilon-1)/(\varepsilon+1)$; the one-half self-energy of the
pair, separated by $2z$, gives the static image potential
\begin{equation}
V(z)=-\frac{\beta e^{2}}{16\pi\varepsilon_0 z}
     =-\frac{\Zeff\,e^{2}}{4\pi\varepsilon_0 z},
\qquad \Zeff=\frac{\beta}{4},
\label{eq:image}
\end{equation}
a Coulomb potential of effective charge $\Zeff$. We use static dielectric
constants $\varepsilon=3.78$ and $9.9$ for \ce{SiO2} and \ce{Al2O3}~\citep{Heinisch2011}
and $\varepsilon\approx4$ for the anisotropic $h$-BN~\citep{Ussenov2024}; for
amorphous \ce{Al2O3} the dielectric response differs somewhat from the
crystalline value~\citep{Momida2006}. The image-force well governs electron
transport near oxide surfaces and has been characterised in \ce{SiO2} by
photoinjection~\citep{Berglund1971}. Its bound levels are the image states, whose
ground level lies at $\Eim=\beta^{2}\times\SI{0.85}{\electronvolt}$, that is
\SI{0.29}{\electronvolt} for \ce{SiO2} and \SI{0.57}{\electronvolt} for
\ce{Al2O3}.

We place the trap at the surface plane and treat the surface as a hard wall, so
that the electron occupies the vacuum half-space $z>0$. The bound state is the
zero-range state of \cref{sec:zerorange} restricted to $z>0$ and renormalised,
$\psi_i^{\mathrm{hs}}=\sqrt2\,\psi_i$. Because $V$ depends only on $z$, the motion
separates into free motion parallel to the surface, with momentum
$\mathbf{k}_\parallel$ and energy $E_\parallel$, and motion perpendicular to it
in $V(z)$, with energy $E_z=E-E_\parallel$ and momentum $q=\sqrt{2mE_z}/\hbar$,
where $E=\hnu-\Eb$ is the excess energy. The perpendicular wave $\varphi_q(z)$ is
the solution of the one-dimensional Schr\"odinger equation in $V(z)$ that
vanishes at the wall. We normalise it per unit $q$, so that it tends to
$\sqrt{2/\pi}\sin(qz+\delta)$ at large $z$. Without $V$ it is
$\sqrt{2/\pi}\sin(qz)$. Because $z$ is a single Cartesian coordinate rather than
a radial coordinate in a three-dimensional central potential, there is no
centrifugal barrier: the perpendicular equation is exactly the $\ell=0$
hydrogenic radial equation, the standard reduction used for image-potential
states at both metal and dielectric surfaces~\citep{Echenique2002, Cole1969}.

The dipole matrix element between $\psi_i^{\mathrm{hs}}$ and the final state
$e^{i\mathbf{k}_\parallel\cdot\boldsymbol{\rho}}\varphi_q(z)/2\pi$ depends on the
polarisation through the component of the field normal ($z$) or parallel
($\parallel$) to the surface. \Cref{app:halfspace} evaluates both components. For
each of them the cross section is the free-space cross section of
\cref{eq:sigma} multiplied by a factor $R_{\mathrm{pol}}(E)$,
\begin{equation}
\sigpd^{(\mathrm{pol})}(\hnu)=R_{\mathrm{pol}}(E)\,\sigpd^{\mathrm{free}}(\hnu),
\qquad \mathrm{pol}=z,\,\parallel,
\label{eq:Rpol}
\end{equation}
where $R_{\mathrm{pol}}$ is the ratio of the half-space to the free-space cross
section at the same $\Eb$ and $\hnu$. It depends on $E$, on $\varepsilon$ through
$V$, and on the image-plane cutoff introduced below. Its dependence on $\Eb$,
which enters through $\kappa$, is weak: it changes by \SI{1}{\percent} when $\Eb$
is varied by \SI{0.05}{\electronvolt}. For light at normal incidence, as in the
measurements of \citet{Ussenov2024}, the electric field lies in the surface plane
whatever the polarisation, and only $R_\parallel$ enters.

\paragraph{Without the image potential.}
For $V=0$ the integrals are closed-form (\cref{app:halfspace}). The normal
component gives $R_z=1$ at every energy. For each final state $|M_z|^{2}$ is
twice its free-space value, and the final states cover only half of the range of
$k_z$ (\cref{app:halfspace}). The in-plane component is suppressed, because the standing wave vanishes at
the wall and the matrix element is proportional to $q$. For
$\Eb=\SI{2.25}{\electronvolt}$ it gives $R_\parallel=0.006$, $0.06$, $0.21$ and
$0.46$ at $E=0.03$, $0.3$, $1.2$ and \SI{3}{\electronvolt}, and
$R_\parallel\propto E$ at threshold. The cross sections then follow $E^{3/2}$ for
the normal and $E^{5/2}$ for the in-plane component. A geometric factor of one
half, as one would estimate by restricting the emission to a half-space,
corresponds to neither component.

\paragraph{The image potential.}
\Cref{eq:image} diverges at $z=0$. This is an artefact of the macroscopic
description, which fails within an image-plane distance $\zc$ of order one Bohr
radius $a_0=\SI{0.529}{\angstrom}$ of the surface, where the continuum dielectric
response breaks down. We replace $V$ by
$-\beta e^{2}/[16\pi\varepsilon_0(z+\zc)]$, the recoil-corrected form used by
\citet{Heinisch2011}, and use $\zc=\SI{1.5}{\bohr}$ for the numbers below. The
cutoff follows from how the material screens the electron: beyond a few lattice
spacings the screening is the static permittivity $\varepsilon$, while closer to
the surface the lattice cannot follow the electron and the response becomes
frequency dependent, involving the optical phonon modes~\citep{Heinisch2011}.
Results are also given for $\zc=\SIrange{1}{2}{\bohr}$ and for $\zc\to0$, where
the cutoff matters.

\begin{figure}[t]
\centering
\includegraphics[width=\linewidth]{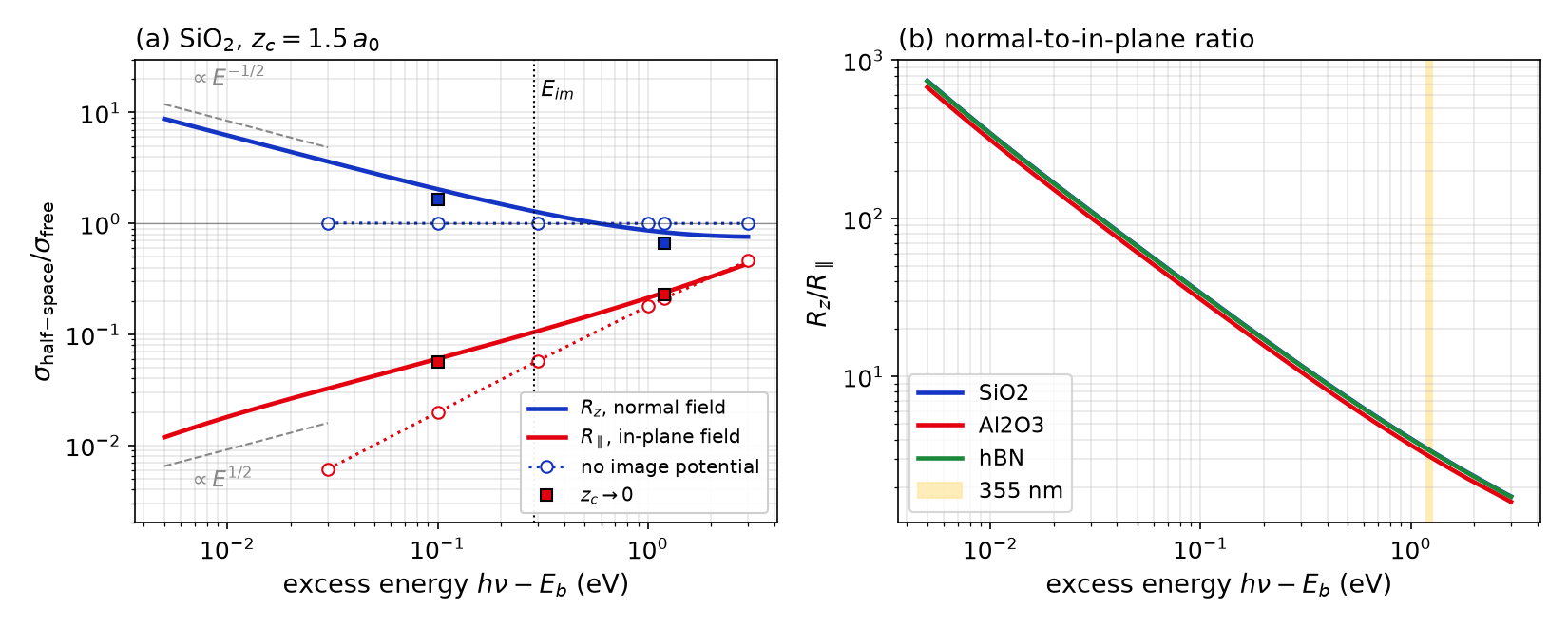}
\caption{Half-space factors of \cref{eq:Rpol}. (a) $R_z$ (blue) and $R_\parallel$
(red) for \ce{SiO2} with $\zc=1.5\,a_0$ (solid lines), without the image potential
(open circles) and for $\zc\to0$ (squares). The dashed lines show the threshold
powers $E^{-1/2}$ and $E^{1/2}$, and the dotted vertical line marks $\Eim$. (b) The
ratio $R_z/R_\parallel$ for the three materials; the band marks the
\SI{355}{\nano\meter} excess energy.}
\label{fig:halfspace}
\end{figure}

\paragraph{The threshold is steepened.}
An attractive tail of $V$ draws the perpendicular wave back toward the surface and
enhances both channels near threshold. Evaluated numerically
(\cref{fig:halfspace}(a)), $R_z$ grows as $E^{-1/2}$ and $R_\parallel$ as
$E^{1/2}$ between \SI{0.01}{} and \SI{0.1}{\electronvolt}, with fitted exponents
of $-0.49$ and $+0.52$. At threshold the cross sections therefore follow $E$ for
the normal component and $E^{2}$ for the in-plane component, one half power below
the free-space laws $E^{3/2}$ and $E^{5/2}$. The onset of the normal component is
linear and that of the in-plane component quadratic; neither is a step. Replacing
a vanishing threshold law by one with a lower exponent when an attractive
long-range tail is present is a general feature of Coulomb-modified thresholds,
not particular to this trap or to the hard-wall boundary condition
used here~\citep{Wigner1948, Sadeghpour2000}. The crossover to the free-space
behaviour is set by $\Eim$: for \ce{SiO2}, $R_z$ falls through unity near
\SI{0.6}{\electronvolt}, about $2\Eim$, and the threshold powers apply below that
energy. Resolving them requires an energy resolution finer than $\Eim$. At coarser
resolution the surface appears as a change of magnitude, not of shape.

\paragraph{Magnitude at the measured energies.}
At the \SI{355}{\nano\meter} excess energy, $E\approx\SIrange{1.2}{1.3}{\electronvolt}$,
the factors are $R_\parallel=0.24$, $0.22$ and $0.24$, and $R_z=0.83$, $0.66$ and
$0.81$, for \ce{SiO2}, \ce{Al2O3} and $h$-BN. The in-plane factor is insensitive to
the model parameters. For \ce{SiO2}, changing $\zc$ from \SI{1}{} to
\SI{2}{\bohr} moves $R_\parallel$ from $0.238$ to $0.239$, and $\zc\to0$ lowers it
to $0.228$. Varying $\varepsilon$ from $3.78$ to $4.2$ changes it by
\SI{2}{\percent}, varying $\varepsilon$ from $9.9$ to $7$ for \ce{Al2O3} changes
it by \SI{4}{\percent}, and varying $\Eb$ by \SI{0.05}{\electronvolt} changes it
by \SI{1}{\percent}. The normal factor depends more strongly on the cutoff: for
\ce{SiO2} it is $0.80$ for $\zc=\SI{1}{\bohr}$, $0.86$ for \SI{2}{\bohr}, and
$0.66$ for $\zc\to0$.

\paragraph{The onset depends on polarisation.}
The ratio $R_z/R_\parallel$ is the dichroism of the surface, that is the ratio of
the cross sections for a field purely normal and purely parallel to the surface.
It is $3.5$ at the \SI{355}{\nano\meter} excess energy, and it grows as $E^{-1}$
towards threshold, to $34$ at \SI{0.1}{\electronvolt} and about $340$ at
\SI{0.01}{\electronvolt}, almost independently of the material
(\cref{fig:halfspace}(b)). A beam at oblique incidence carries both components at
the surface, with weights set by the Fresnel field components for the angle of
incidence and the polarisation. The cross section is then
$\sigpd^{\mathrm{free}}$ multiplied by the weighted sum of $R_z$ and
$R_\parallel$. These numbers rest on the assumptions listed in
\cref{sec:limits}: the potential acts on the final state only, and the trap sits
at the wall.

\section{Application to the measured cross sections}
\label{sec:data}

\Citet{Ussenov2024} charged \ce{SiO2}, \ce{Al2O3} and $h$-BN surfaces in a plasma
and recorded the decay of the surface voltage under pulsed laser illumination at
\SI{532}{\nano\meter} and \SI{355}{\nano\meter}, with the beam incident
perpendicular to the surface. Each decay curve was fitted with
a sum of two exponentials, and the two fitted decay constants were divided by the
photon fluence per pulse to give two cross sections per wavelength
(\cref{tab:ussenov}). We use the fast component, $\sigpd^{(1)}$, whose cross
section is an order of magnitude larger than the slow component's at every
wavelength and material; \cref{sec:discussion} returns to what the slow
component implies. These are, to our knowledge, the only published absolute
photodetachment cross sections for surface-trapped electrons on these
materials, and they are the data against which the model is tested here. The
quoted uncertainties are the $1\sigma$ errors of the fits. They do not include
the uncertainty of the fluence calibration, which is not reported.

\begin{table}[t]
\centering
\caption{Photodetachment cross sections measured by \citet{Ussenov2024}, obtained
by fitting surface-voltage decays with a sum of two exponentials and dividing the
fitted decay constants by the photon fluence per pulse. $\sigpd^{(1)}$ and
$\sigpd^{(2)}$ are the fast and slow components; the uncertainties are the
$1\sigma$ fit errors reported by the authors.}
\label{tab:ussenov}
\footnotesize
\setlength{\tabcolsep}{4pt}
\begin{tabular}{lcccc}
\toprule
 & \multicolumn{2}{c}{$\hnu=\SI{2.33}{\electronvolt}$ (\SI{532}{\nano\meter})}
 & \multicolumn{2}{c}{$\hnu=\SI{3.49}{\electronvolt}$ (\SI{355}{\nano\meter})} \\
\cmidrule(lr){2-3}\cmidrule(lr){4-5}
 & $\sigpd^{(1)}$ (m$^2$) & $\sigpd^{(2)}$ (m$^2$)
 & $\sigpd^{(1)}$ (m$^2$) & $\sigpd^{(2)}$ (m$^2$) \\
\midrule
\ce{SiO2}  & $(2.98\pm0.93)\times10^{-24}$ & $(2.15\pm0.42)\times10^{-25}$ & $(2.45\pm0.31)\times10^{-22}$ & $(1.61\pm0.24)\times10^{-23}$ \\
\ce{Al2O3} & $(9.87\pm0.92)\times10^{-24}$ & $(5.84\pm2.46)\times10^{-26}$ & $(4.78\pm0.28)\times10^{-22}$ & $(5.90\pm0.88)\times10^{-24}$ \\
$h$-BN     & $(1.03\pm0.13)\times10^{-23}$ & $(4.44\pm0.47)\times10^{-25}$ & $(6.04\pm0.78)\times10^{-22}$ & $(8.57\pm2.51)\times10^{-24}$ \\
\bottomrule
\end{tabular}
\end{table}

\subsection{Binding energies}

The ratio of the two measured cross sections of a material determines $\Eb$
without any absolute calibration, because the prefactor $A$ and the common factor
$\sqrt{\Eb}$ cancel in the ratio. For the free-space law
$\sigpd\propto(\hnu-\Eb)^{p}(\hnu)^{-q}$ and the two measurements
$(x_1,\sigma_1)$ and $(x_2,\sigma_2)$ with $x_1>x_2$,
\begin{equation}
\Eb=\frac{k\,x_2-x_1}{k-1},
\qquad k=\left[\frac{\sigma_1}{\sigma_2}\left(\frac{x_1}{x_2}\right)^{q}\right]^{1/p},
\label{eq:ebinv}
\end{equation}
which for $p=3/2$, $q=3$ yields \SI{2.30}{\electronvolt} for \ce{SiO2} and
\SI{2.29}{\electronvolt} for \ce{Al2O3} and $h$-BN. At normal incidence the cross
section is $\sigpd^{\mathrm{free}}R_\parallel$ (\cref{eq:Rpol}), and the ratio no
longer has a closed form. Solving it numerically for the measured ratios gives
$\Eb=\SI{2.25}{\electronvolt}$ for \ce{SiO2}, \SI{2.22}{\electronvolt} for
\ce{Al2O3} and \SI{2.23}{\electronvolt} for $h$-BN. The fit errors of
\cref{tab:ussenov} change these values by \SIrange{0.007}{0.016}{\electronvolt}
(Monte Carlo, \cref{app:numerics}). The shift of \SIrange{0.05}{0.08}{\electronvolt}
from the free-space values arises from the steeper in-plane threshold, which
raises the effective exponent from $p=3/2$ to about $2$; \cref{eq:ebinv} with
$p=2$ gives \SI{2.26}{\electronvolt} for \ce{SiO2}. 

\paragraph{Comparison with the tabulated affinities.}
The values lie above the tabulated electron affinities quoted by
\citet{Ussenov2024} for \ce{SiO2} (\SIrange{0.9}{1.3}{\electronvolt}) and $h$-BN
(\SIrange{1.1}{1.3}{\electronvolt}), by factors of \numrange{1.7}{2.5} and
\numrange{1.7}{2.0}. For \ce{Al2O3} they lie within the quoted range of
\SIrange{1.9}{2.5}{\electronvolt} (\cref{tab:materials}). The three materials
have affinities that differ by up to a factor of two, yet nearly the same $\Eb$.
This is consistent with the observation of \citet{Ussenov2024} that the detachment
yield does not follow the affinity: the relevant barrier is the trap depth rather
than the clean-surface affinity. Because the \SI{532}{\nano\meter} line fixes
$\Eb$ to within about \SI{0.1}{\electronvolt}, as shown below, the data indicate
that $\Eb$ does not follow $\chi$, not that it is independent of the material.

\paragraph{Sensitivity to the model.}
The determination is insensitive to the assumed exponents. Varying $p$ over
$[0.5,2.5]$ and $q$ over $[2,4]$ in \cref{eq:ebinv} shifts $\Eb$ by less than
\SI{0.15}{\electronvolt} (\SIrange{2.17}{2.33}{\electronvolt}). This range is wider
than the physically admissible one. The threshold exponents of \cref{sec:halfspace}
are $p=1$ for the normal and $p=2$ for the in-plane component, and $q$ lies near
$3$. The range is scanned only to show that the deep binding energy does not
depend on the particular threshold form assumed.

\paragraph{Sensitivity to the data.}
The dependence on the measured ratio is logarithmic. For \ce{SiO2}, a ratio of
$30$ would give $\Eb=\SI{2.19}{\electronvolt}$, $100$ would give
\SI{2.26}{\electronvolt}, and $10^{3}$ would give \SI{2.31}{\electronvolt}. The
\SI{532}{\nano\meter} line sits \SIrange{0.08}{0.11}{\electronvolt} above the
inferred $\Eb$ for the three materials, and the inversion is correspondingly
insensitive to the input ratio. The same proximity explains why the three materials
agree to within \SI{0.03}{\electronvolt} of each other (\cref{tab:materials},
\cref{fig:zerorange}(a)): that agreement is largely a consequence of where the
\SI{532}{\nano\meter} line falls, not solely a property of the traps. The result
also depends on how the decay curves are fitted. The single-exponential fit in the
supplementary material of \citet{Ussenov2024} gives ratios of \numrange{24}{43}
instead of \numrange{48}{82}, and $\Eb=\SIrange{2.17}{2.22}{\electronvolt}$. The
slow components give \SIrange{2.15}{2.26}{\electronvolt} (\cref{sec:discussion}).

The conclusion that holds for every fit is therefore that $\Eb$ lies below \SI{2.33}{\electronvolt},
because the cross section at \SI{532}{\nano\meter} is nonzero, and that the ratio
places it within \SIrange{0.1}{0.2}{\electronvolt} of that bound. A more precise
determination requires a probe photon energy further from threshold.

\subsection{Absolute cross sections}

\begin{figure}[t]
\centering
\includegraphics[width=\linewidth]{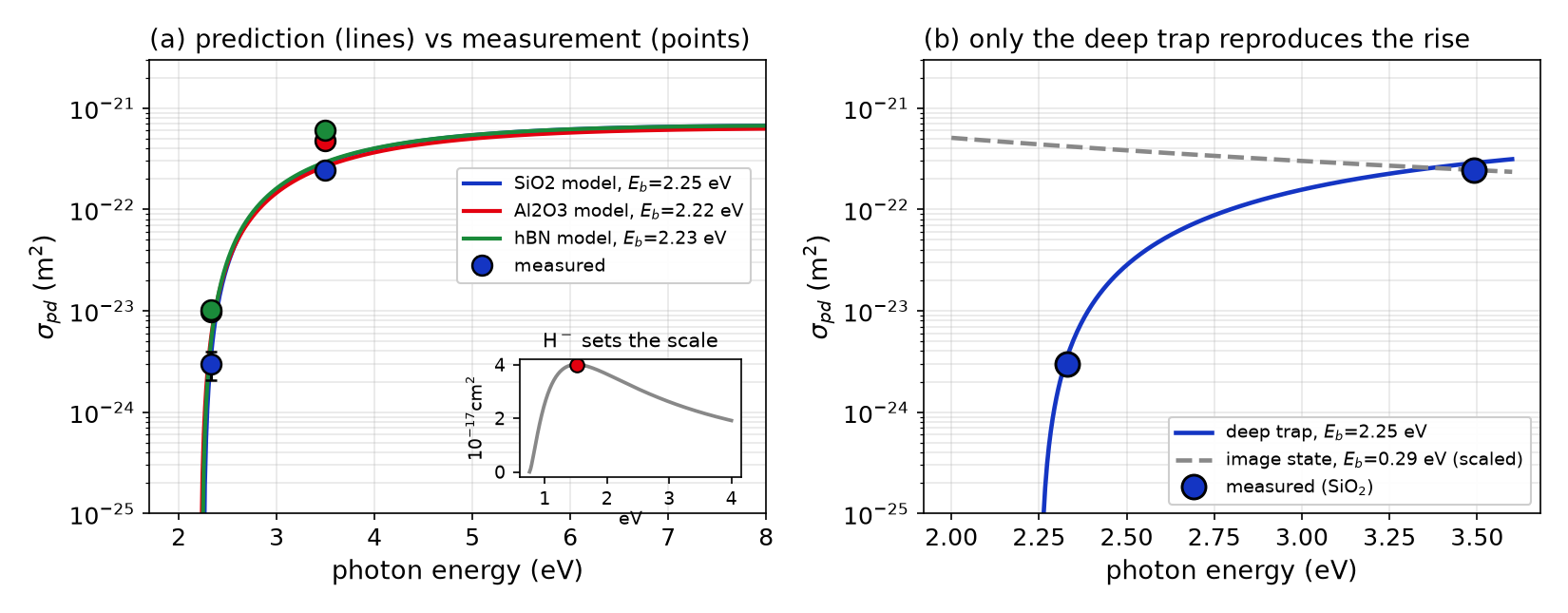}
\caption{Cross section at normal incidence with the $\Eb$ values of
\cref{tab:materials}. (a) Lines are $\sigpd^{\mathrm{free}}R_\parallel$, evaluated
with no free parameter beyond $\Eb$; filled circles are the measured values of
\cref{tab:ussenov} with their $1\sigma$ fit errors. The three model curves nearly
coincide because the three binding energies are within
\SI{0.03}{\electronvolt} of one another. The inset shows the \ce{H^-} benchmark
that sets the absolute scale. (b) Shape comparison for \ce{SiO2}: the solid curve is
the model with $\Eb=\SI{2.25}{\electronvolt}$, and the dashed curve is the
free-space law \cref{eq:sigma} with $\Eb=\Eim=\SI{0.29}{\electronvolt}$ scaled to pass through the
\SI{3.49}{\electronvolt} measurement, so that only the shape is compared. A deep
trap rises between the two measured points; a shallow image state falls.}
\label{fig:zerorange}
\end{figure}

With $\Eb$ from the ratio, the \ce{H^-}-calibrated $A$ from \cref{sec:scale}, and
the half-space factor $R_\parallel$ of \cref{sec:halfspace}, \cref{eq:Rpol}
predicts the absolute cross sections with no remaining freedom. The ratio of
predicted to measured cross section at \SI{3.49}{\electronvolt} is $1.2$ for
\ce{SiO2}, $0.55$ for \ce{Al2O3} and $0.48$ for $h$-BN
(\cref{fig:zerorange}(a)). The fit errors of \cref{tab:ussenov} change these by
$+0.18/-0.13$, $\pm0.04$ and $\pm0.07$, including the \SI{2.7}{\percent}
calibration of $A$. Because $\Eb$ is fixed by matching the
ratio of the two measured cross sections, this residual is identical at both
photon energies by construction, not an independent check at the second
wavelength. The fluence calibration of the measurement is not reported and would scale all
three by a common factor.

Two aspects of this comparison should be separated. The ratio of the two
measurements determines $\Eb$, so the model reproduces that ratio by
construction and it is not a test. The absolute magnitude is the only test beyond the fit: $A$ is fixed
by \ce{H^-} and $R_\parallel$ follows from the half-space model, so nothing in
the prediction was adjusted to the dielectric data. The model carries no
information about the chemical identity of the trap, the local structure of the
surface, or the deviation of the real binding potential from zero range, and it
applies the image potential to the final state only. Reproducing three materials
to within a factor of a few under those assumptions is consistent with a
short-range trap emptying through a p-wave channel at a surface. It does not show
that the description is quantitatively complete, and \cref{tab:materials} shows
that the residual depends on the material. \Cref{tab:inputs} lists what enters the
comparison and how much each input matters.

\paragraph{Optical field at the surface.}
The measured cross sections are defined per incident photon, whereas the model
gives the cross section for the field at the trap. At normal incidence the
tangential field is continuous across the interface and equals $2/(1+n)$ times the
incident field for a substrate of refractive index $n$. The measured value is then
lower than the intrinsic one by $4/(1+n)^{2}$. At \SI{355}{\nano\meter} the
refractive index is $n=1.48$ for fused silica~\citep{Malitson1965}, $1.80$ for the
ordinary ray of sapphire~\citep{Malitson1962}, and $2.27$ for $h$-BN, the last
value from the single-oscillator fit of \citet{Lee2019} extrapolated below its
\SI{450}{\nano\meter} limit. The factor is then $f_{\mathrm{opt}}=0.65$, $0.51$ and $0.37$. The
prediction that corresponds to the measured quantity is $\sigma_{\mathrm{pred}}f_{\mathrm{opt}}$, and
\cref{tab:materials} gives the ratio $r f_{\mathrm{opt}}=0.76$ for \ce{SiO2},
$0.28$ for \ce{Al2O3} and $0.18$ for $h$-BN. The polished, transparent \ce{SiO2}
agrees to within a factor of $1.3$. The two ceramics, \ce{Al2O3}
(\SI{99.5}{\percent}) and $h$-BN (\SI{95}{\percent}), fall below the
measurement by factors of about $4$ and $6$. Single-crystal indices are only a
guide for them, and a rough or porous surface exposes more surface and absorbs
more light per projected area, which raises the measured cross section in
the direction observed. We cannot quantify this from the published data. For the
two ceramics, attributing $r f_{\mathrm{opt}}$ to the effective range requires
$\kappa\rho=0.89$ and $0.93$ (\cref{sec:residual}), close to the pole of the
effective-range expansion.

\begin{table}[t]
\centering
\caption{Materials and predictions at normal incidence. $\varepsilon$ is the static
dielectric constant, $\chi$ the range of tabulated electron affinities quoted in
Table~I of \citet{Ussenov2024}, $\Eb$ the binding energy from the measured
ratio with the half-space kernel, $\Eim=\beta^{2}\times\SI{0.85}{\electronvolt}$
the ground image-state estimate of \cref{sec:halfspace} with
$\beta=(\varepsilon-1)/(\varepsilon+1)$~\citep{Heinisch2011}, $R_\parallel$ the
half-space factor at the \SI{355}{\nano\meter} excess energy for
$\zc=\SI{1.5}{\bohr}$, $r$ the ratio of predicted to measured cross section at
\SI{3.49}{\electronvolt}, $f_{\mathrm{opt}}=4/(1+n)^{2}$ the optical-field factor
at \SI{355}{\nano\meter} (\cref{sec:data}), and $\rho$ the trap effective range
inferred from $r f_{\mathrm{opt}}$, an estimate that attributes the whole
residual to the effective range.}
\label{tab:materials}
\small
\setlength{\tabcolsep}{4pt}
\begin{tabular}{lccccccccc}
\toprule
 & $\varepsilon$ & $\chi$ (eV) & $\Eb$ (eV) & $\Eim$ (eV) & $R_\parallel$ & $r$ & $f_{\mathrm{opt}}$ & $r f_{\mathrm{opt}}$ & $\rho$ (\AA) \\
\midrule
\ce{SiO2}  & 3.78 & 0.9--1.3 & 2.25 & 0.29 & 0.24 & 1.17 & 0.65 & 0.76 & 0.93 \\
\ce{Al2O3} & 9.9  & 1.9--2.5 & 2.22 & 0.57 & 0.22 & 0.55 & 0.51 & 0.28 & 1.17 \\
$h$-BN     & 4.0  & 1.1--1.3 & 2.23 & 0.31 & 0.24 & 0.48 & 0.37 & 0.18 & 1.22 \\
\bottomrule
\end{tabular}
\end{table}

\begin{table}[t]
\centering
\caption{Inputs of the comparison of \cref{sec:data}, their status, and their
effect on the result.}
\label{tab:inputs}
\small
\begin{tabular}{>{\raggedright\arraybackslash}p{3.3cm}>{\raggedright\arraybackslash}p{3.9cm}>{\raggedright\arraybackslash}p{6.6cm}}
\toprule
Input & Status & Effect \\
\midrule
Absolute scale $A$ & calibrated on \ce{H^-}~\citep{Wishart1979} & scales $r$ linearly, \SI{2.7}{\percent} (included) \\
$\Eb$ & fitted to the 355/532 ratio, per material & $\pm\SIrange{0.007}{0.016}{\electronvolt}$ from the fit errors; \SIrange{2.15}{2.26}{\electronvolt} across fit models \\
$\varepsilon$ & literature~\citep{Heinisch2011, Ussenov2024} & $R_\parallel$ changes by \SIrange{2}{4}{\percent} for the ranges of \cref{sec:halfspace} \\
Cutoff $\zc$ & assumed, \SIrange{1}{2}{\bohr} & $R_\parallel$ changes by under \SI{1}{\percent}, and by \SI{5}{\percent} for $\zc\to0$ \\
Field direction & set by the experiment, normal incidence & selects $R_\parallel$; $R_z$ would raise $r$ by a factor of about $3$ \\
Optical field at the surface & included in \cref{tab:materials} & scales $r$ by $4/(1+n)^{2}=\numrange{0.37}{0.65}$ \\
Fluence calibration & not reported & common factor on all three $r$ \\
Bound state, trap position, boundary & assumed (\cref{sec:limits}) & not quantified \\
\bottomrule
\end{tabular}
\end{table}

\subsection{What the residual contains}
\label{sec:residual}

The residual factor $r$ of \cref{tab:materials} is the ratio of the predicted to
the measured cross section. It is not a single effect but the combined size of
three contributions that the model omits, and they do not act in the same
direction.

The first is the effective range. A real binding potential has finite extent, and
in effective-range theory the cross section scales as
$(1-\kappa\rho)^{-1}$~\citep{Ohmura1960}, with $\rho$ the effective range. Since
$A$ was determined from \ce{H^-} it already includes the \ce{H^-} value
$\kappa_{\mathrm{H}}\rho_{\mathrm{H}}\approx0.62$, so this contributes a factor
$(1-\kappa\rho)/(1-\kappa_{\mathrm{H}}\rho_{\mathrm{H}})$. Attributing the whole
residual $r f_{\mathrm{opt}}$ to it gives the effective ranges $\rho$ of
\cref{tab:materials}, \SIrange{0.9}{1.2}{\angstrom}, shorter than the \ce{H^-}
value of \SI{1.4}{\angstrom}. The corresponding products are $\kappa\rho=0.71$,
$0.89$ and $0.93$, to be compared with $0.62$ for \ce{H^-}. For \ce{Al2O3} and
$h$-BN the correction factor $1/(1-\kappa\rho)$ is close to its pole, so the
effective-range expansion is strained there and these two values show that the
zero-range prediction is too low, not that the ranges are measured. The values are
estimates conditional on the attribution. The fit errors of $r$ change them by
\SI{0.05}{\angstrom} for \ce{SiO2} and \SI{0.01}{\angstrom} for the two ceramics,
and a change of \SI{4}{\percent} in $R_\parallel$, the largest variation with
$\zc$ and $\varepsilon$ in \cref{sec:halfspace}, changes them by at most
\SI{0.02}{\angstrom}.

The second is electronic correlation at the trap site, which multiplies the cross
section by a spectroscopic factor $S\le1$ (\cref{app:manyelectron}). It lowers the
prediction, so it can account for $r>1$ only. The third is the distortion of the
bound state by the image potential and by the dielectric response of the wall,
which the model leaves out of the initial state and which changes its overlap
with the final state.

None of the three is separately determined by two measurements per material, and
they partly cancel. This is why the residual is quoted as a combined factor and
why the agreement should be read as an order-of-magnitude test of the mechanism
rather than as a measurement of any one of them.

\subsection{Deep traps, not image states}
\label{sec:deepvsimage}

The threshold law also identifies which levels the measurements address. If the
detached electrons occupied the image states of \cref{eq:image}, whose ground
level lies at \SI{0.29}{\electronvolt} for \ce{SiO2}, then both laser lines would
lie far above threshold, where any photodetachment cross section decreases with
photon energy, and the cross section would fall between \SI{2.33}{} and
\SI{3.49}{\electronvolt}. The measured cross sections instead rise by a factor of
\numrange{48}{82} between the two lines, depending on material (82 for \ce{SiO2},
48 for \ce{Al2O3}, 59 for $h$-BN). \Cref{fig:zerorange}(b) contrasts the two
cases for \ce{SiO2}. The conclusion holds with the half-space factor as well: for a
level at \SI{0.29}{\electronvolt} the in-plane factor raises the cross section at
\SI{3.49}{\electronvolt} relative to \SI{2.33}{\electronvolt}, but the cross
section still falls, by \SI{10}{\percent} instead of $42\,\%$. The trapped electrons that these measurements empty
therefore sit in deep levels just below \SI{2.33}{\electronvolt}, not in the
shallow image states, even though both exist at the same surface.

This is where the two readings of ``trap depth'' introduced in
\cref{sec:concepts} give different answers. Read as a decay model, the
double-exponential fit of \citet{Ussenov2024} returns two time constants, and a
depth can only be assigned to each by assuming a relation between rate and depth.
Read spectroscopically, the two photon energies address the same set of levels
with different cross sections, and the ratio of those cross sections bounds the
level through the inversion of \cref{sec:data}, with no reference to the decay at
all. The bound is tight on one side only, because the \SI{532}{\nano\meter} line
lies within about \SI{0.1}{\electronvolt} of the inferred value. The result is
therefore a statement that the accessible levels lie just below
\SI{2.33}{\electronvolt}, not a measurement of their depth to a few
millielectronvolts. The second reading is what makes this bound meaningful: it
is a property of the level structure, not of the fitting procedure. It also
makes the prediction falsifiable, since a level near \SI{2.25}{\electronvolt}
fixes the entire curve of \cref{fig:zerorange}(a) and not merely the two points
used to locate it.

The level picture extends further than the single number used here. The trap site
is a many-electron system, and each accessible final state of the site after
detachment defines its own threshold (\cref{app:manyelectron}). What we determine
from two photon energies is the lowest of these, the level whose threshold both
laser lines lie above. A scan would show whether that level is isolated or
whether further thresholds open at higher photon energy, and would therefore
distinguish a single deep level from a manifold of them. Neither possibility is
excluded by the present data.

\section{Discussion}
\label{sec:discussion}

\subsection{The double-exponential decay}

\Citet{Ussenov2024} report both a fast and a slow cross section,
$\sigpd^{(1)}$ and $\sigpd^{(2)}$, at each wavelength for all three materials
(\cref{tab:ussenov}). Matching the \SI{355}{\nano\meter} point of each \ce{SiO2}
component individually to the model of \cref{sec:data}, with no use of the
\SI{532}{\nano\meter} point, gives apparent depths of \SI{2.35}{\electronvolt}
for the fast component and \SI{3.2}{\electronvolt} for the slow one. The second
value exceeds \SI{2.33}{\electronvolt}, but the model vanishes below threshold, so
the slow component could not be detected at \SI{532}{\nano\meter} if
\SI{3.2}{\electronvolt} were its depth. It is detected: every material shows a
clearly nonzero $\sigpd^{(1)}$ and $\sigpd^{(2)}$ at \SI{532}{\nano\meter}
(\cref{tab:ussenov}). The absolute magnitude of the slow component alone
therefore does not give its depth.

The ratio of the two photon energies places each component just below the
\SI{532}{\nano\meter} line: $\Eb=\SI{2.25}{\electronvolt}$ from the fast
component and \SI{2.25}{\electronvolt} from the slow one for \ce{SiO2},
\SI{2.22}{} and \SI{2.26}{\electronvolt} for \ce{Al2O3}, and \SI{2.23}{} and
\SI{2.15}{\electronvolt} for $h$-BN. The inversion is insensitive to the input
ratio this close to threshold (\cref{sec:data}). The agreement therefore shows
that both components have thresholds below \SI{2.33}{\electronvolt}, and it does
not fix either threshold independently to better than about
\SI{0.1}{\electronvolt}.

A single level is the simplest reading of this result, but the data do not
require it. For a Gaussian distribution of levels combined with the model of
\cref{sec:data}, the measured $355/532$ ratio of \numrange{48}{82} excludes any
distribution whose bulk lies below about \SI{2.2}{\electronvolt}, for which the
ratio stays below $35$ irrespective of width. It admits a narrow distribution
centred at \SI{2.25}{\electronvolt} with a standard deviation below about
\SI{0.07}{\electronvolt}. It equally admits a broad distribution centred above
\SI{2.33}{\electronvolt}, in which the \SI{532}{\nano\meter} signal comes from
the low-energy tail: a centre at \SI{2.5}{\electronvolt} with a standard deviation
of \SI{0.2}{\electronvolt} gives a ratio of about $87$. The two decay rates alone
cannot separate these cases, and a wavelength scan can.

The two components do not differ in threshold but in magnitude. At the threshold
that the ratio gives for the slow component, the model overpredicts its
\SI{355}{\nano\meter} cross section by factors of $18$, $42$ and $38$ for
\ce{SiO2}, \ce{Al2O3} and $h$-BN. Attributing this to a spectroscopic factor
would require $S\approx\numrange{0.02}{0.06}$ for a level of the same kind as the
fast one, which is small. \Citet{Ussenov2024} suggest instead that the second
decay arises from surface-bound anions such as OH$^{-}$, a different species with
its own cross section, and the present result does not contradict that
suggestion.

What could produce two decay rates at one depth is not settled by the present
data. Apart from a different species, one candidate is a spatial average over surface regions with the same
trap energy but different local coupling or defect density; another is two
distinct relaxation channels from the same level. Similar dispersive kinetics
are seen in trap spectroscopy~\citep{Teyssedre2021}; resolving the origin here
requires a wavelength-resolved measurement of each component separately.

\subsection{What a wavelength scan would test}
\label{sec:scan}

The model makes three predictions that a scan can confront, and they are
independent of one another and of the absolute cross-section scale.

The first is the shape of $\sigpd(\hnu)$ itself. At normal incidence the model
predicts a rise from threshold to $1.9$ times the \SI{355}{\nano\meter} value at
\SI{5}{\electronvolt}, followed by a nearly flat maximum, within
\SI{10}{\percent} of $\SI{6.7e-22}{\square\meter}$ above \SI{6}{\electronvolt}
for \ce{SiO2}. The component normal to the surface peaks near
$\SI{4.3}{\electronvolt}\approx2\Eb$. The second is the steepened onset of
\cref{sec:halfspace}, linear for the normal and quadratic for the in-plane
component. It develops only below $\Eim\approx\SI{0.3}{\electronvolt}$, so
resolving it requires a trap-depth resolution at that scale. More generally, a measured action spectrum
constrains the areal density of occupied trap levels per unit binding energy,
$D(\Eb)$ in \si{\per\square\meter\per\electronvolt}, which is the product of
the density of levels and their occupancy on the charged surface, through
$\sigpd^{\mathrm{obs}}(\hnu)=\int D(\Eb)\,\sigpd(\hnu,\Eb)\,d\Eb$; recovering
$D(\Eb)$ from $\sigpd^{\mathrm{obs}}$ is an ill-posed inversion, since the
threshold kernel smooths the distribution, and resolving structure at the
\SI{0.3}{\electronvolt} scale of $\Eim$ requires data clean enough that a
regularised inversion (e.g.\ Tikhonov) does not have to trade that resolution
away against noise amplification; we have not quantified the noise level this
requires. The third is the polarisation dependence of \cref{sec:halfspace}: light
polarised normal to the surface is favoured over parallel polarisation by the
factor $R_z/R_\parallel$, which is $3.5$ at the \SI{355}{\nano\meter} excess
energy and $34$ at \SI{0.1}{\electronvolt}.

Four requirements follow for such a scan.
\begin{enumerate}
\item \emph{Coverage and sampling.} The scan should start well below the expected
onset, extend beyond \SI{5}{\electronvolt}, and sample the onset with a bandwidth
and step below one third of $\Eim$ (about \SI{0.1}{\electronvolt}). The photon
fluence should be calibrated at every wavelength.
\item \emph{Linearity in fluence.} A log-log slope of one separates single-photon
detachment from two-photon signals. The check is most needed at
\SI{532}{\nano\meter}, where the excess energy is only about
\SI{0.1}{\electronvolt}. It should be repeated at different initial surface
charge, because the field of the trapped charge lowers the threshold and the shift
grows with the charge density.
\item \emph{Polarisation and geometry.} The angle of incidence and the polarisation
must be reported. The field component normal to the surface is zero for
s-polarised light at any angle and, for p-polarised light, scales with the sine of
the angle of incidence times the Fresnel transmission, so that normal incidence
drives only the in-plane component. The change of the optical field at the surface
must be separated from the intrinsic dichroism, which the model gives as
$R_z/R_\parallel$.
\item \emph{Component amplitudes.} The amplitude of each decay component should be
tracked against wavelength on the same initial charge population. A new final-state
threshold of one trap changes the rate, and therefore the cross section, but not
the charge that the trap releases at saturating fluence. A new trap level changes
the releasable charge. Together, the rate and the saturated amplitude distinguish
the two cases, which the cross section alone cannot do.
\end{enumerate}

A temperature dependence provides a further handle: phonon-assisted detachment
near threshold, set by the same electron-phonon coupling that governs
desorption~\citep{Heinisch2011}, broadens the onset over a scale of order
$k_{\mathrm{B}}T\approx\SI{25}{\milli\electronvolt}$ at room temperature, about
one tenth of $\Eim$ for \ce{SiO2}, and should fill in the sub-threshold region as
the surface is warmed.

We are constructing a tunable-wavelength photodetachment experiment for these
measurements. Its results, and their comparison with the model of this paper, will
be reported separately.

\subsection{Limitations}
\label{sec:limits}

Several approximations bound the present result. The hard-wall boundary
condition used for the continuum assumes the electron cannot enter the solid.
This holds when the conduction band lies above the vacuum level, that is for a
negative electron affinity, and is an approximation for \ce{SiO2} and
\ce{Al2O3}, whose affinities are positive so that an electron can penetrate the
surface. The image potential acts on the final state only: the bound state is
the free zero-range state truncated at the wall, and it is distorted neither by
the image potential nor by the dielectric response, both of which would change
its overlap with the final state. The trap is placed at the surface plane. The
reflected wave interferes with the outgoing one, so the factors $R_{\mathrm{pol}}$
depend on the distance of the trap from the wall, as quantified in \cref{app:step}.

Although the hard wall is an approximation for a positive affinity, it separates
the conclusions that depend on the boundary from those that do not. Two
conclusions are independent of it: a nonzero cross section at
\SI{532}{\nano\meter} requires a threshold below \SI{2.33}{\electronvolt}, and
the rise by a factor of \numrange{48}{82} between the two lines excludes levels
lying far below both. Three conclusions depend on it: the magnitude of the cross
section, the threshold powers and the polarisation dependence, which all rest on the
perpendicular continuum being a standing wave in the vacuum half-space. In
addition, an electron excited from the trap can enter the conduction band, which
lies $\chi\approx\SIrange{0.9}{2.5}{\electronvolt}$ below the vacuum level for a
positive affinity (\cref{tab:materials}), and a decay of the surface potential
does not distinguish this from emission into vacuum. The analysis assumes
emission into vacuum, so that $\Eb$ is measured from the vacuum level. If the
charge loss proceeded through the conduction band, the measured threshold would
refer to the conduction-band minimum and the depth below the vacuum level would
be larger by $\chi$. The two photon energies of \citet{Ussenov2024} cannot
separate these cases.

The zero-range approximation itself is more strained here than for \ce{H^-}. It
requires the trap to be small compared with the size of the bound state it
supports, $1/\kappa=\sqrt{\hbar^{2}/2m\Eb}$, which is \SI{2.2}{\angstrom} for
\ce{H^-} but only \SI{1.3}{\angstrom} for a \SI{2.25}{\electronvolt} trap,
comparable to a single Si--O bond length. The effective-range correction of
\cref{sec:data} partly accounts for this, but a trap this localised already
tests the edge of the model's validity, and the agreement with \citet{Ussenov2024}
should be read with that in mind.

The \SI{532}{\nano\meter} measurement used in the inversion of \cref{sec:data} sits close enough
to threshold that two further effects could matter and are not included here.
Schottky lowering by the field of the trapped surface charge is of order
$\sqrt{e^{3}F/4\pi\varepsilon_0}$. With the surface charge densities of
\citet{Ussenov2024}, \SI{3.75e12}{\per\square\meter} for \ce{SiO2} and $h$-BN and
\SI{1.03e13}{\per\square\meter} for \ce{Al2O3}, the field cannot exceed
$F=\sigma/\varepsilon_0$, and the lowering is then at most \SI{10}{\milli\electronvolt}
and \SI{16}{\milli\electronvolt}. This is about a tenth of the excess energy at
\SI{532}{\nano\meter} and is small compared with the other uncertainties of the
inversion. Two-photon detachment at \SI{532}{\nano\meter}
($2\hnu=\SI{4.66}{\electronvolt}$, well above $\Eb$) cannot be excluded from the
published data alone. At the fluence of \citet{Ussenov2024}, \SI{0.030}{\joule\per\square\centi\meter}
in \SI{9}{\nano\second}, the photon flux is \SI{9e24}{\per\square\centi\meter\per\second},
and the two-photon channel would compete with the single-photon channel only for a
two-photon cross section above about \SI{3e-45}{\centi\meter\tothe{4}\second}. A
linear-fluence check at that wavelength would settle it. Neither effect would
change the qualitative conclusion that the traps are deep, but either could shift
the specific value of $\Eb$ within the range already flagged in
\cref{sec:data}.

The half-space factors are computed in the length gauge. The bound state is the
free zero-range state and the final state includes the image potential, so the two
are not eigenstates of the same Hamiltonian, and the velocity gauge would give a
different result. The length gauge weights the large-$r$ tail of the bound state,
which is the part that the zero-range form describes best. The size of the gauge
difference is not computed here.

The optical field at the surface, which scales the measured cross sections by
$4/(1+n)^{2}$ at normal incidence, is discussed in \cref{sec:data}.

The model describes the optical transition into a continuum and treats every
excited electron as detached. A measured charge loss also requires that the
electron leaves the surface region. We write this as an efficiency
$\eta=S\,P_{\mathrm{esc}}\le1$ that multiplies the cross section, with $S$ the
spectroscopic factor of \cref{app:manyelectron} and $P_{\mathrm{esc}}$ the
probability that the excited electron does not return to a trap. The comparison of
\cref{sec:data} corresponds to $\eta$ near one for \ce{SiO2}. For the two
ceramics the prediction is below the measurement, which $\eta\le1$ cannot repair. Other defect populations
may have a smaller $\eta$, and a $P_{\mathrm{esc}}$ that depends on the excess
energy, so the absolute scale found here should not be transferred to them
without measurement.

\paragraph{Finite barrier and trap position.}
Replacing the hard wall by a potential step of height $\chi$, and moving the trap
from inside the solid to above the surface (\cref{app:step}), leaves $\Eb$ for
emission at \SIrange{2.20}{2.22}{\electronvolt} and changes $r$ by a factor of
about two with the trap position. If injection into the conduction band is
counted, $\Eb$ rises to \SIrange{3.1}{3.5}{\electronvolt} for \ce{SiO2}. The data
of \citet{Ussenov2024} do not separate the channels.

\paragraph{Scope of the test.}
The comparison rests on two photon energies for each of three materials from one
experiment. The binding energy is fixed by those two points and lies just below
the \SI{532}{\nano\meter} photon energy for that reason, so the data cannot show
traps whose threshold lies above it. The absolute scale is the only test beyond the
fit, and it is constrained to a factor of several by the choices of trap position,
final-state channel and optical field, so it cannot discriminate between the
variants. The choices of cutoff, kernel and boundary were made after the data were
known. The threshold exponents and the polarisation ratio are predictions that
these data do not test, and \cref{sec:scan} states the measurements that
would.

The remaining steps are therefore the combination of the finite barrier with the
image potential, and a bound state computed in the same potential as the final
state. The formalism of Bronold and
Fehske, which treats the electron at a dielectric wall as a quantum scattering
problem with the image potential and the surface barrier both retained,
provides the framework for it~\citep{Bronold2015, Heinisch2011}.

\section{Conclusion}

We have derived an expression for the photodetachment cross section of an
electron bound at a dielectric surface. A zero-range model, with its absolute
scale determined by \ce{H^-}, combined with the half-space factors for a hard wall
and an image potential, reproduces the measured cross sections of three
engineering dielectrics at normal incidence to within a factor of about two for a
hard wall. Once the optical field at the surface is included, the prediction is
within a factor of $1.3$ for \ce{SiO2} and about $4$ to $6$ below the measurement
for the \ce{Al2O3} and $h$-BN ceramics, and the trap position and the final-state
channel change it by up to a factor of five (\cref{sec:limits}).

The dielectric half-space modifies the final state. The wall suppresses the field
component parallel to the surface, and the image potential lowers the threshold
exponents to $1$ for the normal and $2$ for the in-plane component. The cross
section therefore depends on light polarisation, with a normal-to-in-plane ratio of
$3.5$ at the \SI{355}{\nano\meter} excess energy that grows to $34$ at
\SI{0.1}{\electronvolt}. These predictions are not tested by the present data. The
measured cross sections give binding energies of
\SIrange{2.2}{2.25}{\electronvolt}, just below the \SI{532}{\nano\meter} photon
energy. They lie above the tabulated electron affinities of \ce{SiO2} and $h$-BN
and within the range quoted for \ce{Al2O3}, and they are nearly the same for the
three materials, which is consistent with the observation that the detachment
yield does not follow the affinity. A tunable-wavelength scan with controlled
polarisation provides a direct test of the predictions and turns photodetachment
into a quantitative probe of dielectric surface-charge traps.

\appendix

\section{Zero-range matrix element}
\label{app:derivation}

The normalised bound state is
$\psi_i(\mathbf{r})=\sqrt{\kappa/2\pi}\,e^{-\kappa r}/r$, for which
$\int|\psi_i|^{2}\,d^{3}r=2\kappa\int_0^\infty e^{-2\kappa r}\,dr=1$. Its
momentum-space wavefunction is the Fourier transform
\begin{equation}
\tilde{\psi}_i(\mathbf{k})=\int e^{-i\mathbf{k}\cdot\mathbf{r}}\psi_i(\mathbf{r})\,d^{3}r
=\sqrt{\frac{\kappa}{2\pi}}\int \frac{e^{-\kappa r}}{r}\,e^{-i\mathbf{k}\cdot\mathbf{r}}\,d^{3}r
=\frac{\sqrt{8\pi\kappa}}{k^{2}+\kappa^{2}},
\end{equation}
using $\int (e^{-\kappa r}/r)\,e^{-i\mathbf{k}\cdot\mathbf{r}}\,d^{3}r
=4\pi/(k^{2}+\kappa^{2})$. For a plane-wave final state
$\psi_f=e^{i\mathbf{k}\cdot\mathbf{r}}$ the dipole matrix element is a single
position-space integral that the transform evaluates directly, because
$\mathbf{r}\,e^{-i\mathbf{k}\cdot\mathbf{r}}=i\nabla_{\!\mathbf{k}}\,e^{-i\mathbf{k}\cdot\mathbf{r}}$:
\begin{equation}
\mathbf{M}(\mathbf{k})=\langle\psi_f|\mathbf{r}|\psi_i\rangle
=\int e^{-i\mathbf{k}\cdot\mathbf{r}}\,\mathbf{r}\,\psi_i(\mathbf{r})\,d^{3}r
=i\nabla_{\!\mathbf{k}}\int e^{-i\mathbf{k}\cdot\mathbf{r}}\psi_i(\mathbf{r})\,d^{3}r
=i\nabla_{\!\mathbf{k}}\tilde{\psi}_i(\mathbf{k}),
\end{equation}
which yields \cref{eq:matrix}. The symbol $\mathbf{M}$ denotes this one matrix
element throughout; only the argument, not the operator, lives in momentum space.
The transition rate per final state from \cref{eq:golden} is proportional to
$\omega\,|\hat{\mathbf{e}}\!\cdot\!\mathbf{M}|^{2}$. Only $\mathbf{M}$ depends on
the polarisation, and the average over the direction of the unit vector
$\hat{\mathbf{e}}$ is isotropic,
$\langle(\hat{\mathbf{e}}\!\cdot\!\mathbf{M})(\hat{\mathbf{e}}\!\cdot\!\mathbf{M})^{*}\rangle
=\tfrac13|\mathbf{M}|^{2}$, so the rate becomes
$\tfrac13\omega\,|\mathbf{M}|^{2}$; the factor $\omega$ is carried through
unchanged. The sum over final states at fixed energy becomes an integral over the
outgoing momentum, $\sum_f\to\int d^{3}k/(2\pi)^{3}=\int\rho(E_f)\,dE_f\,d\Omega/4\pi$,
with the free-particle density of states
$\rho_{\mathrm{DOS}}(E_f)=mk/(2\pi^{2}\hbar^{2})\propto k$~\citep[\S21]{Landau2013}. Using
$k^{2}+\kappa^{2}=2m\hbar\omega/\hbar^{2}$ and $k\propto(\hnu-\Eb)^{1/2}$,
\begin{equation}
\sigma(\omega)\propto
\omega\,\frac{\kappa\,k^{2}}{(k^{2}+\kappa^{2})^{4}}\,k
\;\propto\;
\frac{\sqrt{\Eb}\,(\hnu-\Eb)^{3/2}}{(\hnu)^{3}},
\end{equation}
which is \cref{eq:sigma}. The peak at $\hnu=2\Eb$ follows from
$d[(\hnu-\Eb)^{3/2}(\hnu)^{-3}]/d(\hnu)=0$, and gives $A=8\Eb\,\sigma_{\max}$;
the accepted \ce{H^-} value $\sigma_{\max}=\SI{4.0e-17}{\square\centi\meter}$
near $\Eb=\SI{0.754}{\electronvolt}$~\citep{Wishart1979} fixes $A$.

\section{Half-space matrix element}
\label{app:halfspace}

This appendix evaluates the dipole matrix element for the half-space model of
\cref{sec:halfspace}, in atomic units. The bound state is
$\psi_i^{\mathrm{hs}}(\mathbf{r})=\sqrt2\,\sqrt{\kappa/2\pi}\,e^{-\kappa r}/r$ for
$z>0$, normalised because $|\psi_i|^{2}$ is even in $z$. The final states are
$\psi_f=e^{i\mathbf{k}_\parallel\cdot\boldsymbol{\rho}}\,\varphi_q(z)/2\pi$, with
$\varphi_q$ the perpendicular wave of \cref{sec:halfspace}, normalised to
$\delta(\mathbf{k}_\parallel-\mathbf{k}_\parallel')\,\delta(q-q')$, and energy
$E_f=(k_\parallel^{2}+q^{2})/2$.

The two-dimensional transform of the bound state is
\begin{equation}
\int d^{2}\rho\;e^{-i\mathbf{k}_\parallel\cdot\boldsymbol{\rho}}\,\frac{e^{-\kappa r}}{r}
=\frac{2\pi}{s}\,e^{-sz},
\qquad s=\sqrt{\kappa^{2}+k_\parallel^{2}},
\end{equation}
so that the components of $\mathbf{M}=\langle\psi_f|\mathbf{r}|\psi_i^{\mathrm{hs}}\rangle$
reduce to one-dimensional integrals over $z$,
\begin{align}
M_z&=\sqrt{\frac{\kappa}{\pi}}\;\frac{1}{s}\int_0^\infty z\,\varphi_q(z)\,e^{-sz}\,dz,
\label{eq:Mz}\\
M_x&=-i\sqrt{\frac{\kappa}{\pi}}\;\frac{k_x}{s^{3}}\int_0^\infty \varphi_q(z)\,(sz+1)\,e^{-sz}\,dz .
\label{eq:Mx}
\end{align}
The second follows from $x\,e^{-ik_x x}=i\,\partial_{k_x}e^{-ik_x x}$ applied to
the transform. The sum over final states in \cref{eq:golden} becomes
$\int d^{2}k_\parallel\,dq$. With $d^{2}k_\parallel=2\pi\,dE_\parallel$,
$dq=dE_z/q$, and the average over the azimuth of $\mathbf{k}_\parallel$, which
replaces $k_x^{2}$ by $k_\parallel^{2}/2$,
\begin{equation}
\sigpd^{(\mathrm{pol})}\propto\hnu\int_0^{E}\frac{2\pi\,dE_z}{q}\,\overline{|M_{\mathrm{pol}}|^{2}},
\end{equation}
with the prefactor and constants of \cref{eq:golden}. The same expression
evaluated for plane waves in full space, with
$\overline{|M|^{2}}=4\kappa\,(k^{2}/3)/[\pi^{2}(k^{2}+\kappa^{2})^{4}]$, gives
\cref{eq:sigma}. $R_{\mathrm{pol}}$ is the ratio of the two expressions at the same
$E$ and $\kappa$.

For $V=0$, $\varphi_q=\sqrt{2/\pi}\sin qz$ and the integrals are elementary,
\begin{equation}
\overline{|M_z|^{2}}=\frac{8\kappa\,q^{2}}{\pi^{2}(k^{2}+\kappa^{2})^{4}},
\qquad
\overline{|M_\parallel|^{2}}=\frac{\kappa}{\pi^{2}}\,
\frac{k_\parallel^{2}\,q^{2}\,(3s^{2}+q^{2})^{2}}{s^{6}\,(k^{2}+\kappa^{2})^{4}},
\end{equation}
with $k^{2}=k_\parallel^{2}+q^{2}$. For each final state $\overline{|M_z|^{2}}$ is
twice the free-space value, and the final states cover half of the range of
$k_z$, so that $R_z=1$. The in-plane element is proportional to $q$ at small
momenta, which gives $R_\parallel\propto E$ at threshold, and $R_\parallel=1.1$ at
\SI{10}{\electronvolt} for $\Eb=\SI{2.3}{\electronvolt}$.

With the image potential, $\varphi_q$ is computed numerically
(\cref{app:numerics}) and inserted in \cref{eq:Mz,eq:Mx}. A common
simplification multiplies the free-space matrix element by the Coulomb factor
$C_0^{2}(\eta)=2\pi\eta/(1-e^{-2\pi\eta})$ evaluated at the wall, with
$\eta=\Zeff\sqrt{\SI{13.6}{\electronvolt}/E_z}$. We tested it against the direct
evaluation and do not use it. For the normal component of \ce{SiO2} at the
\SI{355}{\nano\meter} excess energy the factorised form gives an enhancement of
about $4.7$, where the direct evaluation gives $R_z=0.66$ for $\zc\to0$. The bound
state extends over $1/\kappa\approx\SI{1.3}{\angstrom}$, which is comparable to the
Coulomb length of the potential, and the wave is not enhanced uniformly over it.

\section{Finite barrier and trap position}
\label{app:step}

This appendix replaces the hard wall of \cref{app:halfspace} by a potential step,
$V=0$ for $z>0$ and $V=-\chi$ for $z<0$, with equal electron masses and no image
potential, and places the zero-range trap at $(0,0,z_0)$. Atomic units are used.

The bound state is $\psi_i(\boldsymbol\rho,z)=N\int\frac{d^{2}k}{(2\pi)^{2}}\,
e^{i\mathbf{k}\cdot\boldsymbol\rho}\,g_k(z)$, where $g_k$ is the Green function of
$-\tfrac12\partial_z^{2}+V(z)+\Eb+k^{2}/2$ with the source at $z_0$. For $z_0>0$ it
is
\begin{align}
g_k(z)&=\frac{1}{\kappa_v}\Bigl[e^{-\kappa_v|z-z_0|}+\varrho\,e^{-\kappa_v(z+z_0)}\Bigr],
&& z>0,\\
g_k(z)&=\frac{1+\varrho}{\kappa_v}\,e^{-\kappa_v z_0}\,e^{\kappa_s z},
&& z<0,
\end{align}
with $\kappa_v=\sqrt{2\Eb+k^{2}}$, $\kappa_s=\sqrt{2(\Eb-\chi)+k^{2}}$ and
$\varrho=(\kappa_v-\kappa_s)/(\kappa_v+\kappa_s)$. The second term in the first
line is the image of the trap in the step. It gives the hard wall for $\varrho=-1$
and the free state for $\varrho=0$. For $z_0<0$ the same construction applies with
the two sides exchanged. $N$ follows from $\int|\psi_i|^{2}d^{3}r=1$, which by
Parseval's theorem is $N^{-2}=\int\frac{d^{2}k}{(2\pi)^{2}}\int g_k^{2}\,dz$.

At $E_z=E-E_\parallel>0$ there are two final states of the one-dimensional problem,
$\varphi_v$ incident from the vacuum and $\varphi_s$ incident from the solid, with
$q=\sqrt{2E_z}$, $q_s=\sqrt{2(E_z+\chi)}$ and the amplitude reflection and
transmission coefficients of a step. For $-\chi<E_z<0$ there is one state, which
decays in the vacuum. All are normalised per unit energy. The time reverse of
$\varphi_v$ is an electron that leaves into the vacuum, so $|M(\varphi_v)|^{2}$ is
the emission and $|M(\varphi_v)|^{2}+|M(\varphi_s)|^{2}$ the total absorption.
With the dipole origin at the trap,
\begin{equation}
M_z=\frac{N}{2\pi}\int\varphi^{*}(z)\,(z-z_0)\,g_k(z)\,dz,\qquad
M_x=\frac{N}{2\pi}\,2ik_x\int\varphi^{*}(z)\,\frac{\partial g_k}{\partial(k^{2})}\,dz,
\end{equation}
and the cross section is $\hnu\,2\pi\int dE_\parallel\sum_\alpha\overline{|M_\alpha|^{2}}$
with the normalisation of \cref{app:halfspace}.

\paragraph{Results for the data of Ussenov et al.}
The hard wall of \cref{sec:data} is replaced by a potential step of height $\chi$, with
equal electron masses and no image potential, and places the zero-range trap at a
height $z_0$ above ($z_0>0$) or below the surface. Penetration into the solid and
reflection at the interface are then included. For emission into the vacuum,
$\Eb$ does not change: \SIrange{2.20}{2.22}{\electronvolt} for all three
materials, against \SIrange{2.22}{2.25}{\electronvolt} for the hard wall
(\cref{tab:step}). The ratio $r$ depends on the trap position. For \ce{SiO2} it is
\numrange{0.5}{0.7} at the surface, \numrange{0.85}{0.95} at $z_0=2\,a_0$ and
$1.5$ at $4\,a_0$, so the position alone moves $r$ by a factor of about two, which
is the size of the residual itself. If the charge loss includes injection into
the conduction band followed by drift to the back electrode, the optical threshold
lies at $\Eb-\chi$. The inversion then gives $\Eb=\SIrange{3.1}{3.5}{\electronvolt}$
for \ce{SiO2} and \SI{3.4}{\electronvolt} for $h$-BN, with $r$ between $1$ and $5$.
For \ce{Al2O3} no $\Eb$ below \SI{3.75}{\electronvolt} reproduces the measured
ratio. The data of \citet{Ussenov2024} do not separate the two channels, and the
absolute scale constrains the trap position to a factor of about two.

\begin{table}[t]
\centering
\caption{Binding energy $\Eb$ (eV) and ratio $r$ for the data of
\citet{Ussenov2024} at normal incidence, for the hard wall of \cref{sec:data} and
for the potential step of \cref{app:step}, with $\chi=\SIrange{0.9}{1.3}{\electronvolt}$
for \ce{SiO2}, \SI{1.9}{\electronvolt} for \ce{Al2O3} and \SI{1.2}{\electronvolt}
for $h$-BN. Emission: electrons that leave into the vacuum. Total: emission plus
injection into the conduction band, with $\Eb$ referred to the vacuum level. A dash
marks a case without a solution: $\Eb-\chi$ below \SI{0.3}{\electronvolt}, or no
$\Eb$ below \SI{3.75}{\electronvolt}.}
\label{tab:step}
\small
\begin{tabular}{lccc}
\toprule
 & \ce{SiO2} & \ce{Al2O3} & $h$-BN \\
 & $\Eb$ / $r$ & $\Eb$ / $r$ & $\Eb$ / $r$ \\
\midrule
Hard wall & 2.25 / 1.2 & 2.22 / 0.55 & 2.23 / 0.48 \\
Step, emission, $z_0=0$ & 2.22 / 0.5--0.7 & --- & 2.21 / 0.23 \\
Step, emission, $z_0=2\,a_0$ & 2.22 / 0.85--0.95 & --- & 2.21 / 0.36 \\
Step, emission, $z_0=4\,a_0$ & 2.22 / 1.5 & 2.20 / 0.77 & 2.21 / 0.60 \\
Step, total, $z_0=0$ & 3.1--3.5 / 2.3--3.0 & --- & 3.36 / 1.05 \\
Step, total, $z_0=-6\,a_0$ & 3.1--3.5 / 5.1--5.2 & --- & 3.42 / 2.12 \\
\bottomrule
\end{tabular}
\end{table}

Three checks were made. For $\chi=0$ the total ratio to the free-space cross
section is $1$ within \SI{1}{\percent} for both polarisations and for every
$z_0$, because the two scattering states are the plane waves $\pm q$. The absolute
scale of the code relative to the first-principles zero-range cross section is
$2.59$, constant to \SI{0.1}{\percent} for $\Eb=\SIrange{1.5}{3}{\electronvolt}$ and
$\hnu=\SIrange{2.3}{4}{\electronvolt}$, and it equals the effective-range factor
$1/(1-\kappa_{\mathrm{H}}\rho_{\mathrm{H}})=2.64$ of \ce{H^-} within
\SI{2}{\percent}. The decay of $g_k$ into the solid is $\kappa_s$, so the case
$\Eb-\chi<\SI{0.3}{\electronvolt}$ is excluded. The grid is \SI{0.025}{\bohr} over
$\pm\max(60,\,28/\kappa_{\min}+|z_0|)\,a_0$, with 64-point Gauss--Legendre
quadrature in $E_\parallel$ on each side of $E_z=0$.

\section{Numerical methods}
\label{app:numerics}

\Cref{eq:ebinv} of \cref{sec:data} gives the free-space binding energy in closed
form, and the absolute scale is
$A=8\Eb^{\mathrm{H^-}}\sigma_{\max}^{\mathrm{H^-}}=2.41\times10^{-20}\,\mathrm{m^{2}\,eV}$.
The remaining procedures are collected here.

\paragraph{Perpendicular wave.}
In atomic units the radial function $u(z)$ for $V(z)=-\Zeff/(z+\zc)$ satisfies
$u''=[-2\Zeff/(z+\zc)-q^{2}]\,u$ with $u(0)=0$ and $u'(0)=1$, where
$q=\sqrt{2E_z}$. We integrate outward to $z_{\max}=\max(150,\,30\cdot2\pi/q)\,a_0$,
capped at $4000\,a_0$. The squared asymptotic amplitude $B^{2}$ is the mean of
$k(z)\,[u^{2}+(u'/k)^{2}]$ over the last $30\,\%$ of the range, with
$k(z)=\sqrt{q^{2}+2\Zeff/(z+\zc)}$, which is the WKB invariant and keeps the
amplitude accurate down to $E_z\approx\SI{2}{\milli\electronvolt}$. The
wall enhancement is $G=1/(qB^{2})$ and the normalised wave is
$\varphi_q=\sqrt{2/\pi}\,q\sqrt{G}\,u$. For $\zc\to0$, $G$ reproduces
$C_0^{2}(\eta)$ to \SI{0.1}{\percent}.

\paragraph{Half-space factors.}
The integrals of \cref{eq:Mz,eq:Mx} are evaluated with the trapezoidal rule on a
\SI{0.01}{\bohr} grid to $100\,a_0$, where $e^{-sz}<10^{-17}$. The integral over $E_z$ uses
16-point Gauss--Legendre quadrature in $\ln E_z$ from $\min(\SI{2}{\milli\electronvolt},E/3)$
to $E$, and continues the integrand flat below that limit, where it tends to a
constant. In the limit $V=0$ the code reproduces the closed forms of
\cref{app:halfspace}. $R_z$ and $R_\parallel$ are tabulated at 21 excess energies
between \SI{5}{\milli\electronvolt} and \SI{8}{\electronvolt} for each material at
$\Eb=\SI{2.25}{\electronvolt}$ and interpolated in log-log. The dependence on
$\Eb$ enters through $\kappa$ and is \SI{1}{\percent} for a change of
\SI{0.05}{\electronvolt}, so the table is not recomputed in the inversion.

\paragraph{Checks.}
The closed forms of \cref{app:halfspace} for $V=0$ were tested against a direct
two-dimensional numerical integration of the half-space matrix element in
cylindrical coordinates, without the transform of the bound state; the two agree to
five digits for both components. The wall enhancement $G$ reproduces $C_0^{2}$ to
\SI{0.1}{\percent}, which fixes the normalisation of $\varphi_q$ because
$\varphi_q\approx\sqrt{2/\pi}\,C_0\,qz$ near the wall. The free-space prefactor
reproduces $\sigma_{\max}^{\mathrm{bare}}=4\pi/(3c\kappa^{2})=\SI{1.5e-17}{\square\centi\meter}$
for \ce{H^-} (\cref{sec:scale}).

\paragraph{Binding energy and uncertainty.}
$\Eb$ is the root of
\begin{equation}
\frac{\sigpd^{\mathrm{free}}(3.49)\,R_\parallel(3.49-\Eb)}
{\sigpd^{\mathrm{free}}(2.33)\,R_\parallel(2.33-\Eb)}
=\frac{\sigma_1}{\sigma_2},
\end{equation}
where $\sigma_1/\sigma_2$ is the measured ratio and photon energies are in
\si{\electronvolt}. The $1\sigma$ fit errors of \cref{tab:ussenov} are
propagated by Monte Carlo, with independent Gaussian errors on each cross section
and \num{1500} draws. The calibration of $A$ enters as a log-normal factor of
\SI{2.7}{\percent} on $r$. The fluence calibration is not included.

\paragraph{Effective range.}
The \ce{H^-} values used in \cref{sec:data} are
$\kappa_{\mathrm{H}}=\SI{0.235}{\per\bohr}$ and
$\rho_{\mathrm{H}}=\SI{2.65}{\bohr}$, giving
$\kappa_{\mathrm{H}}\rho_{\mathrm{H}}\approx0.62$. Solving
$r=(1-\kappa\rho)/(1-\kappa_{\mathrm{H}}\rho_{\mathrm{H}})$ for $\rho$ gives the
values in \cref{tab:materials}.

\section{Many-electron formulation}
\label{app:manyelectron}

\Cref{eq:golden} treats one active electron. The trap is a many-electron system,
and this appendix gives the general expression and the conditions under which it
reduces to the one-electron form.

Let $\Psi_i$ be the $N$-electron state of the trap site holding the extra
electron, and $\Psi_f^{(N-1)}$ the $(N-1)$-electron state of the same site after
detachment, with the freed electron in a continuum state $\varphi_{\mathbf{k}}$.
The final state of the whole system is the antisymmetrised product
$\Psi_f=\mathcal{A}\{\Psi_f^{(N-1)}\varphi_{\mathbf{k}}\}$, and the sum in
\cref{eq:golden} runs over both the final states of the remaining site and the
continuum of the freed electron. Because the dipole operator is a sum of
one-electron operators, the $N$-electron matrix element collapses to a
one-electron integral:
\begin{equation}
\langle\Psi_f|\textstyle\sum_j\mathbf{r}_j|\Psi_i\rangle
=\langle\varphi_{\mathbf{k}}|\mathbf{r}|\psi^{d}\rangle,
\qquad
\psi^{d}(\mathbf{r})=\sqrt{N}\!\int\!\Psi_f^{(N-1)*}(\mathbf{r}_2\ldots\mathbf{r}_N)\,
\Psi_i(\mathbf{r},\mathbf{r}_2\ldots\mathbf{r}_N)\,d\mathbf{r}_2\ldots d\mathbf{r}_N ,
\label{eq:dyson}
\end{equation}
where $\psi^{d}$ is the Dyson orbital for that pair of states~\citep{MelaniaOana2007,
Almbladh1985}. \Cref{eq:golden} therefore holds as written with
$\psi_i\to\psi^{d}$, and the many-electron problem enters only through the
properties of $\psi^{d}$.

Three consequences follow. First, the Dyson orbital is not normalised: its norm
is the spectroscopic factor $S=\lVert\psi^{d}\rVert^{2}\le1$, which multiplies
the cross section, so the one-electron result is an upper bound and
$\sigpd=S\,\sigpd^{(1)}$. Second, $\Eb$ is the difference of the exact
$N$- and $(N-1)$-electron energies, so it includes the electronic relaxation of
the site and is the relaxed rather than the frozen-orbital binding energy. The
relaxation is electronic only: the nuclei do not move during the optical
transition, so $\Eb$ is the vertical (optical) threshold and not the thermal
trap depth. The two differ by the lattice relaxation energy of the trapped
state, which the present model does not include. Since we take $\Eb$ from the
measured threshold ratio rather than from a calculation, the values in
\cref{tab:materials} are optical thresholds by construction.
Third, the asymptotic decay of $\psi^{d}$ is governed by
$\kappa=\sqrt{2m\Eb}/\hbar$ with this exact $\Eb$. Near threshold the matrix
element is dominated by the large-$r$ tail of the orbital, which is why the
zero-range form of \cref{sec:zerorange}, built from that tail, survives the
many-electron generalisation with $\Eb$ taken from experiment.

The factor $\sqrt{N}$ in \cref{eq:dyson} belongs to the transition amplitude, where
it accounts for the indistinguishability of the electrons of the site. It is not a
population multiplier. In the single-channel approximation,
$\sigpd=S\,\sigpd^{(1)}$ is the cross section of one occupied trap, with no
further factor of $N$ and none for the other electrons at the site. The response
of a surface is obtained by multiplying $\sigpd$ by the number of occupied
traps, and each additional final state contributes its own partial cross section.

Each accessible final state $\Psi_f^{(N-1)}$ defines its own Dyson orbital,
binding energy, and threshold. The ground state of the remaining site gives the
lowest threshold used here; excited final states give additional thresholds at
higher photon energy, as observed in the photodetachment spectrum of
\ce{La^-}~\citep{Walter2020}. In an action spectrum these would appear as steps
above the main onset. They are, however, degenerate with a distribution of trap
depths, so a step alone does not distinguish the two.

The spectroscopic factor is not determined by the two measured cross sections.
Attributing the whole residual $r$ of \cref{tab:materials} to $S$ would require
$S=0.85$ for \ce{SiO2}, but $S\le1$ cannot account for \ce{Al2O3} and $h$-BN,
where the one-electron result under-predicts. Correlation is therefore one
contribution to the residual alongside the effective range and the distortion of
the bound state, and none of them is separately constrained by the present data.
A measured cross section also contains the probability $P_{\mathrm{esc}}$ that the
excited electron leaves the surface region instead of returning to a trap. It
multiplies $S$ in the efficiency $\eta=S\,P_{\mathrm{esc}}$ of \cref{sec:limits}
and is not computed here.

\section*{Code availability}
The \textsc{Python} modules \texttt{photodetachment\_theory.py}, which implements
\cref{eq:sigma,eq:Rpol}, computes the half-space factors, performs the
binding-energy inversion and regenerates \cref{fig:halfspace,fig:zerorange}, and
\texttt{halfspace\_step.py}, which implements \cref{app:step}, are available from
the corresponding author upon request.

\section*{Acknowledgements}
This project is funded by Holland High Tech | TKI HSTM via PPP Innovation Scheme
(PPP-I) for public-private partnerships.

\bibliography{ref}

\end{document}